\documentclass[twocolumn,amsmath,amssymb,aps, prl,
showkeys,showpacs, superscriptaddress, floatfix] {revtex4-2}
\usepackage{graphicx, soul}
\usepackage[usenames,dvipsnames]{color}
\usepackage{bm}
\usepackage[colorlinks=true,breaklinks=true,allcolors=blue]{hyperref}
\usepackage{dcolumn}
\usepackage{slashed}
\usepackage{mathtools}
\usepackage{multirow}
\usepackage{comment}
\usepackage{amsmath}
\usepackage{BOONDOX-cal}

\usepackage{tikz}
\usetikzlibrary{shapes.misc, decorations.markings}
\tikzset{
  every picture/.style={baseline=(current bounding box.center)}
  ,bullet/.style={fill, circle, inner sep=1pt}
  ,bigbullet/.style={fill, circle, minimum size=4pt}
}
\usetikzlibrary{shapes.geometric}   
\usetikzlibrary{calc,decorations.pathmorphing}
\usetikzlibrary{decorations.pathreplacing}
\usetikzlibrary{decorations.markings,arrows.meta}
\usetikzlibrary{shapes}
\usepackage{pgf}
\usetikzlibrary{calc}

\allowdisplaybreaks

\newcommand{\vertices}[1]{
\draw (0, 0) node[fill, circle, minimum size = 0.5mm, inner sep = 0]{};
  \draw (3, 0) node[fill, circle, minimum size = 0.5mm, inner sep = 0]{};
  \draw (0, 3) node[fill, circle, minimum size = 0.5mm, inner sep = 0]{};
  \draw (3, 3) node[fill, circle, minimum size = 0.5mm, inner sep = 0]{};
}

\usetikzlibrary{shapes.misc}
\tikzset{cross/.style={cross out, draw=black, thick, fill=none, minimum size=2*(#1-\pgflinewidth), inner sep=0pt, outer sep=0pt}, cross/.default={3pt}}

\allowdisplaybreaks

\begin{document}
\title{
Full conformal field theory of two-dimensional critical loop models}
\author{Gefei Cai}
\email{caigefei1917@pku.edu.cn}
\affiliation{Beijing International Center for Mathematical Research, Peking University, PR China}
\author{Jesper Lykke Jacobsen}
\email{jesper.jacobsen@phys.ens.fr}
\affiliation{Laboratoire de Physique de l'École Normale Supérieure, ENS, Université PSL, CNRS, Sorbonne Université, Université Paris Cité, Paris, France}
\author{Shengzhi Jin}
\email{jinshengzhi@stu.pku.edu.cn}
\affiliation{School of Mathematical Sciences, Peking University, PR China}
\author{Paul Roux}
\email{paul.roux@sissa.it}
\affiliation{SISSA and INFN, via Bonomea 265, 34136 Trieste, Italy}
\affiliation{Institut de Physique Théorique, CEA, CNRS, Université Paris-Saclay}
\author{Hubert Saleur}
\email{hubert.saleur@cea.fr}
\affiliation{Institut de Physique Théorique, CEA, CNRS, Université Paris-Saclay}
\author{Xin Sun}
\email{xinsun@bicmr.pku.edu.cn}
\affiliation{Beijing International Center for Mathematical Research, Peking University, PR China}
\author{Baojun Wu}
\email{wubaojun@bit.edu.cn}
\affiliation{School of Mathematics and Statistics, Beijing Institute of Technology, PR China}
\author{Zijie Zhuang}
\email{Zijie.Zhuang@unige.ch}
\affiliation{Section of Mathematics, University of Geneva, Switzerland}
 
\begin{abstract}
  We propose an exact formula for 4-point bulk correlation functions in critical two-dimensional
  loop models with primary fields $V_{(r,s)}$ characterized by $2r$ legs and a parameter \(s\)
  that describes diagonal fields for $r=0$ and the momentum of legs for $r>0$. We present two
  different approaches: an algebraic method based on fusion in the affine Temperley-Lieb
  category and the identification of a global symmetry, and a probabilistic method based on
  conformal loop ensemble and Liouville theory. The validity of both methods transcends the
  specific example presented, and advances the determination of general correlation functions in
  non-unitary models of random geometry.
\end{abstract}
\maketitle 

\noindent{\bf Introduction.}
It is well known that two-dimensional (2D) loop models are conformally invariant, but can they be fully described by a conformal field theory (CFT)?

Loop models describe the universal properties of the \(Q\)-state Potts model and the O(\(n\)) model~\cite{nie82, fsz87} and have a long history in physics \cite{j09}.
Their critical properties have been studied intensely by probabilists through Schramm--Loewner Evolution (SLE) and Conformal Loop Ensembles (CLE)~\cite{msw-non-simple, msw-cle-lqg}.
A key result of these studies has been the proof of the conformal invariance of the 3-point function in  some cases \cite{acsw21}.

Physicists used conformal invariance to determine critical exponents in loop models \cite{n84,DF84,df85,sd87}. More recently, the bootstrap technique has also been used with partial success \cite{prs16,hjs20,gnjrs21,nrj23}.
However, a crucial issue remains: can conformal loop models be described by a genuine CFT? Indeed, this is far from obvious, since both the statistical weighting and the observables are described non-locally.

A crucial property of CFTs is that their correlation functions are fully determined by 2- and 3-point functions of primary fields.
This follows from a general factorization principle:
4-point functions reveal the dynamical content of the CFT, being a sum over exchanged fields of the product between OPE coefficients and conformal blocks. In CFTs solved exactly so far, 
this is also the {\em full} dynamical content; thus, in minimal models \cite{DF84,df85} and Liouville field theory \cite{zz96}, the 4-point functions serve mainly as a tool
to determine the OPE coefficients. 
In the case of loop models, the 4-point functions have been determined by the bootstrap \cite{hjs20,gnjrs21,nrj23};
the 3-point functions have been obtained recently by guesswork \cite{nrj23,JNRR25,acjnrsw26}, checked numerically and proved in a few cases \cite{acsw21};
but 4-point functions do not factorize over 3-point functions as above \cite{nrj23,rrj26}.
This raises the key question as to what extent factorization can be used in these models, and more deeply, whether
the non-locality of loops might hinder their description in terms of a local CFT altogether.



 
In this Letter, we report how $N$-point functions can still be related to 3-point functions. However, this requires an algebraic understanding of the factorization whose origin is an extended symmetry. We focus on 4-point functions on the sphere (plane) as an example.



\smallskip

\noindent{\bf Critical loop models.}
The CFT of critical loop models is parametrized by a coupling  constant $\beta^2$
such that ${\rm Re}\, \beta^2 > 0$.
We take generic values of $n$ and $Q=n^2$; our main interest is the interval $\beta^2 \in [\frac12, \frac32]$ corresponding to $0 \le n \le 2$.
The torus partition function can be computed \cite{fsz87} from the Coulomb gas (CG) method \cite{nie82}. It determines the central charge $c$ and the loop fugacity $n$,
\begin{equation}
\label{cn}
c = 13 - 6\beta^2 - 6\beta^{-2} \,, \qquad n = -2\cos(\pi\beta^2) \,,
\end{equation}
of the underlying O(\(n\)) or $Q$-state Potts model ($Q=n^2$).
It also determines the {\em spectrum}, a set of primary fields \(V_{(r,s)}\) with left and right conformal dimensions \((\Delta, \bar\Delta) = (\Delta_{(r,s)}, \Delta_{(r,-s)})\) which can be written as
\begin{equation}
\label{Drs}
 \Delta_{(r,s)} = P_{(r,s)}^2 - P_{(1,1)}^2 \,, \quad P_{(r,s)} = \frac12(r \beta-s \beta^{-1}) \,.
\end{equation}
The parameters take values \(r \in \frac{1}{2}\mathbb{N}\) and \(s \in \mathbb{C}\), subject to the constraint that the conformal spin \(rs \in \mathbb{Z}\) \cite{nrj23}. If $r=0$ and $s+\beta^2 \in \mathbb{N}^*$ the field is degenerate at level $s + \beta^2$. In geometrical terms, a field \(V_{(r,s)}\) with \(r>0\) inserts \(2r\) open loop segments, each taking a phase $z = {\rm e}^{i \pi s}$ when winding around the insertion point, while a diagonal field \(V_{(0,s)}\) modifies the weight of loops that surround it, replacing $n$ by \(w =2\cos(\pi s)\)~\cite{gjnrs23}.
Using short-hands $i = (r_i,s_i)$ and $x_{ij} = x_i - x_j$, the 3-point function $\left\langle V_1(x_1) V_2(x_2) V_3(x_3) \right\rangle$ on the sphere, is non-zero when $r_1+r_2+r_3 \in \mathbb{N}$ \cite{nrj23} and reads \cite{JNRR25,acjnrsw26}
\begin{eqnarray}
 \frac{C_{123}}{|x_{12}|^{2(\Delta_1+\Delta_2-\Delta_3)} |x_{13}|^{2(\Delta_1+\Delta_3-\Delta_2)} |x_{23}|^{2(\Delta_2+\Delta_3-\Delta_1)}} \,, \nonumber \\
\label{C123}
C_{123} = \hspace{-0.5cm}\prod_{\epsilon_1,\epsilon_2,\epsilon_3=\pm} \hspace{-0.4cm}\Gamma_{\beta}^{-1}\big(\tfrac{\beta+\beta^{-1}}{2}+\tfrac{\beta}{2}\big| \sum_i \epsilon_i r_i\big|+\tfrac{\beta^{-1}}{2} \! \sum_i \epsilon_i s_i\big) \ \ \
\end{eqnarray}
where $\Gamma_\beta$  is the Barnes double gamma function.

\smallskip

\noindent{\bf 4-point functions.}
A generic 4-point function on the sphere can be represented by the following picture:
\begin{align}
\label{4ptpic}
\bigl\langle V_1(0) V_2(x) V_3(1) V_4(\infty) \bigr\rangle =
  \hspace{-0.3cm}\begin{tikzpicture}[scale=0.5]
    \draw (-2,1.2) circle (.2 and .5);
    \draw (-2,-1.2) circle (.2 and .5);
    \begin{scope}[shift={(2,1.2)}, xscale=.4]
      \draw (0,-.5) arc (-90:90:.5);
      \draw[dashed] (0,.5) arc (90:270:.5);
    \end{scope}
    \begin{scope}[shift={(2,-1.2)}, xscale=.4]
      \draw (0,-.5) arc (-90:90:.5);
      \draw[dashed] (0,.5) arc (90:270:.5);
    \end{scope}
    \draw[out=0, in=180] (-2,1.7) to (0,.9) to (2,1.7);
    \draw[out=0, in=180] (-2,-1.7) to (0,-.9) to (2,-1.7);
    \draw[out=0, in=0, looseness=2.5] (-2,-.7) to (-2,.7);
    \draw[out=180, in=180, looseness=2.5] (2,-.7) to (2,.7);
    \node[draw, cross out, inner sep=2pt] at (-2,1.2) {};
    \node[draw, cross out, inner sep=2pt] at (2,1.2) {};
    \node[draw, cross out, inner sep=2pt] at (2,-1.2) {};
    \node[draw, cross out, inner sep=2pt] at (-2,-1.2) {};
    \node[left] at (-2.4, 1.3) {$V_2$};
    \node[right] at (2.4, 1.3) {$V_3$};
    \node[right] at (2.4,-1.3) {$V_4$};
    \node[left] at (-2.4,-1.3) {$V_1$};
    \begin{scope}[xscale=.4]
      \draw[very thick, blue] (0,-.9) arc (-90:90:.9);
      \draw[dashed, very thick, blue] (0,.9) arc (90:270:.9);
    \end{scope}
  \end{tikzpicture} \,,
\end{align}
where $V_i$ represent operator insertions, and the blue cut partitions the 4-punctured
sphere into two `pants', which are topologically 2-punctured discs.
The picture makes sense both in the continuum limit and on a finite lattice. In the former
case, $V_i$ are Virasoro primaries, while in the latter they are leading eigenstates
of the lattice Hamiltonian $H = -\sum_{k=1}^{L_i} e_k$ within the irreducible
modules ${\cal W}_{(r_i,s_i)}^{L_i}$ of the unoriented Jones--Temperley--Lieb algebra ${\sf uJTL}_{L_i}(n)$
on $L_i$ sites. This algebra is generated by the identity and
\begin{align}
  e_k  =  \begin{tikzpicture}[scale=0.32, baseline={([yshift=-2.8ex]current bounding box.north)}]]
    \foreach \i in {1, 3, 4, 5, 6, 8} {
      \node[bullet] at (\i, 0) {};
      \node[bullet] at (\i, 2) {};
    }
    \node at (2, 1) {$\dots$};
    \node at (7, 1) {$\dots$};
    \draw (1, 0) -- (1, 2);
    \draw (3, 0) -- (3, 2);
    \draw (6, 0) -- (6, 2);
    \draw (8, 0) -- (8, 2);
    \draw (4.0, 0) node[below] {$_k$} to[out=90, in=90, looseness=2] (5, 0) node[below] {\ \ $_{k+1}$};
    \draw (4, 2) to[out=-90, in=-90, looseness=2] (5, 2);
  \end{tikzpicture} \,, \quad
  u  = 
  \begin{tikzpicture}[scale=0.32, baseline={([yshift=-2.8ex]current bounding box.north)}]]
    \foreach \i in {0, 1, 2, 5, 6, 7}{ \node[bullet] at (\i, 0) {}; \node[bullet] at (\i, 2)
      {}; } \node at (3.5, 1)
    {$\dots$}; \foreach \i in {0, 1, 5, 6}{ \draw (\i, 0) to[out=90, in=-90] (\i+1, 2); }
    \foreach \i in {2, 7}{ \draw (\i, 0) to[out=90, in=-130] (\i+0.5, 1); } \foreach \i in {0,
      5}{ \draw (\i-0.5, 1) to[out=50, in=-90] (\i, 2); }
  \end{tikzpicture} \,,
\end{align}
subject to the relations (for all $k \in \mathbb{Z}_{L_i}$)
\begin{align}
 e_k e_{k\pm1} e_k = e_k \,, \quad
 e_k^2  = n e_k \,, \quad
 u e_k  = e_{k+1} u
\end{align}
as well as $u^{L_i} = 1$ and $e_1 u^2 = e_1 e_2 \cdots e_{L_i-1}$. The modules ${\cal W}_{(r_i,s_i)}^{L_i}$
are spanned by non-crossing link patterns on $L_i$ sites with $2r_i$ defects and $L_i/2-r_i$ pairings (cups).
There is a weight $n$ per contractible loop and, if $r_i = 0$, so that loops can close
around puncture $i$, a weight $w_i$ per loop around $i$. In the 4-point function,
the $2r_i$ legs from each insertion
must go to, or around, some other insertion. We require $\sum_{i=1}^4 r_i \in \mathbb{N}$.
When $r_i = r_j$ and $r_k = r_l$ for some bipartition $(ij|kl)$ of $\{1,2,3,4\}$, we can have
channel loops between $ij$ and $kl$. Their weight is $w_s$ for $(12|34)$, $w_t$ for $(14|23)$
and $w_u$ for $(13|24)$ \cite{gjnrs23}.

The lattice construction brings several key insights. A pairwise matching of legs, 
respecting the cyclic order around each puncture, defines a combinatorial map (cmap)
\cite{gjnrs23, gnjrs21}. This cmap is unique for 3 punctures, but not for 4. However, if
we fix the representation $V=V_{(r,s)}$ by which legs connect across the cut, we get a unique
composition of two 3-point cmaps \cite{rjs26}. Notice that this is consistent with the lattice fusing developed in \cite{im25}:
we have $r \in |r_1-r_2| + \mathbb{N}$, since pairs of points on the cut can pair by going around
the crotch of the pant.

\smallskip

\noindent{\bf Extended $O(n)$ symmetry.}
Algebraically, each loop transports $[1]$, the fundamental representation of $O(n)$.  Therefore
the spin chain underlying $V$ is defined on the state space ${\cal S}_{L} = [1]^{\otimes L}$.  If
loops were allowed to cross, their diagram algebra would be the Brauer algebra ${\sf B}_{L}(n)$
\cite{brauer37}.  Any morphism on ${\cal S}_{L}$ that commutes with all Brauer diagrams is in
the span of the action of $O(n)$: the two algebras are Schur-Weyl dual \cite{dh09}. But since
our loops are non-crossing, ${\sf B}_{L}(n)$ is replaced by its subalgebra ${\sf
  uJTL}_{L}(n)$. The commutant of ${\sf uJTL}_{L}(n)$ is the Read-Saleur algebra
${\cal O}_{L}(n)$ \cite{rs07} which is strictly larger than $O(n)$. We have then the
decomposition \cite{jrs22,rjs26}
\begin{align}
\label{eq:11}
\mathcal{S}_L = \bigoplus_{r = \left\{ L/2 \right\}}^{\left\lfloor L/2 \right\rfloor} \bigoplus_{s \in \frac{1}{r} \mathbb{Z} \cap
  (-1, 1]} \mathcal{W}^L_{(r, s)} \otimes \Lambda_{(r, s)} \ ,
\end{align}
where $\{x\} = x- \lfloor x \rfloor$ denotes the fractional value, and $\Lambda_{(r, s)}$ are the irreducibles of
$\mathcal{O}_L(n)$. For $n$ generic, the $\Lambda_{(r, s)}$ do not depend on $L$ \cite{jrs22}: they reveal a
global symmetry, independent of conformal symmetry. As $L \to \infty$, for the critical loop model,
$\mathcal{W}^L_{(r, s)}$ is replaced by the conformal module $\mathcal{W}_{(r,s)}$, for which
$V_{(r,s)}$ is a highest weight.  Notice that ${\rm dim}\, \Lambda_{(r,s)}$ already appear as
multiplicities in the torus partition function \cite{fsz87,rs01,rj07}.

\smallskip

\noindent{\bf Categorical formulation.}
Above we have tacitly assumed $n \ge L$ integer. 
But it is possible to make sense of the algebra ${\cal O}_L(n)$ for
generic {\em complex} values of $n$, just like the Deligne category does for the group $O(n)$ \cite{br19}.
To this end, one introduces \cite{rjs26} a category with objects $[1]^{\otimes L}$ and morphisms
$[1]^{\otimes L} \to [1]^{\otimes L'}$ generalizing the ${\sf uJTL}_{2r}(n)$ diagrams. The irreducibles $\Lambda_{(r,s)}$ are then the images of the simple
idempotents $P_{2r}(e^{i \pi s})$ of this category, defined by the relations (for $k \in \mathbb{Z}_{2r}$)
\begin{align}
 e_k P_{2r}(z) = 0 \,, \quad
 u P_{2r}(z) = z P_{2r}(z) \,, \quad
 z^{2r} = 1 \,.
\end{align}
They were studied in \cite{lm23}, but we prefer to write them differently, as a product of the Abelian factor
$\tfrac{1}{2r} \sum_{k=0}^{2r-1} z^{-k} u^k$ and $S := 1-f(e_1,\ldots,e_{2r})$, where $f$ is cyclically
symmetric in its arguments, while $S$ is the unique solution of $\sum_{k=1}^{2r} e_k S = 0$. For instance,
\begin{align}
\label{P2z}
 P_2(z) = \frac{1}{2}(1 + zu) \left\{1 - \frac{1}{n + z w}(e_1 + e_2) \right \} \,.
\end{align}

\smallskip

\noindent{\bf Global symmetry factor.}
Numerical analysis of the crossing equations \cite{nrj23} shows that \eqref{4ptpic} takes the form
\begin{align}
\label{globsymfac}
 \left\langle V_1V_2V_3V_4 \right\rangle = \sum_{(r, s)} \frac{C_{12(r, s)} C_{(r,s)34}}{C_{\text{id}(r, s)(r, s)}}
 g^M_{(r, s)}
 \mathcal{G}_{(r, s)}(x) \,,
\end{align}
with $C_{ijk}$ from \eqref{C123}; $\text{id} = V_{(0,1-\beta^2)}$ is the identity;
$\mathcal{G}_{(r, s)}(x)$ is a non-chiral conformal block, $M$ is the chosen cmap, and
$g^M_{(r, s)}$ is a factor whose origin is the global symmetry.  It is a rational function of
$n$, $w_i$ and the channel weight, which is $w := w_s$, since \eqref{4ptpic} and
\eqref{globsymfac} are s-channel expansions.  A main result of this Letter is an expression for
this global symmetry factor.  We resolve the identity $\operatorname{id}_{\mathcal{S}}$ for the states
propagating across the cut,
\begin{align}
\label{eq:49}
\operatorname{id}_{\mathcal{S}} = \!\!\!\!\! \sum_{{\cal L},{\cal L}' \in \mathcal{B}_{(r, s)}} \!\!\!\!\!\!\!
  G^{-1}_{{\cal L},{\cal L}'} | {\cal L} V_{(r, s)} \rangle \circ P_{2r}(e^{i \pi s}) \circ \langle
  {\cal L}' V_{(r, s)} | \,,
\end{align}
with $\mathcal{B}_{(r, s)} = \{ | {\cal L} V_{(r, s)} \rangle \}_L$  an eigenbasis of 
$H$ in $\mathcal{W}^L_{(r, s)}$, and $G$ is the Gram matrix in $\mathcal{W}^L_{(r, s)}$.
One finds \cite{rjs26}
\begin{align}
\label{id-decomp}
g_{(r, s)} = (P_{\Lambda_{(r, s)}}^{\Lambda_3 \times \Lambda_4})^{\dagger} \circ P_{2r}(e^{i \pi s}) \circ
  P^{\Lambda_1 \times \Lambda_2}_{\Lambda_{(r, s)}} \,,
\end{align}
a result that is {\em independent} of $L$, where the first and last morphisms project the fusion
product according to the cmap on either side of the cut.

\smallskip

\noindent{\bf Examples.}
Using \eqref{P2z} we first consider \eqref{4ptpic} for four 1-leg operators, $V_i = V_{(1/2,0)}$.
The three possible cmaps are
$M_s = \begin{tikzpicture}[scale = 0.1, baseline={([yshift=-2.8ex]current bounding box.north)}]]
    \coordinate (base) at (0, 1);
    \node[left] at (0, 0) {$_1$};
    \node[left] at (0, 3) {$_2$};
    \node[right] at (3, 3) {$_3$};
    \node[right] at (3, 0) {$_4$};
    \draw[red,thick] (0, 0) -- (0, 3);
    \draw[red,thick] (3, 0) -- (3, 3);
    \fill (0, 0) circle(3ex);
    \fill (3, 0) circle(3ex);
    \fill (0, 3) circle(3ex);
    \fill (3, 3) circle(3ex);
  \end{tikzpicture}$,
$M_t = \begin{tikzpicture}[scale = 0.1, baseline={([yshift=-2.8ex]current bounding box.north)}]]
    \coordinate (base) at (0, 1);
    \node[left] at (0, 0) {$_1$};
    \node[left] at (0, 3) {$_2$};
    \node[right] at (3, 3) {$_3$};
    \node[right] at (3, 0) {$_4$};
    \draw[red,thick] (0, 0) -- (3, 0);
    \draw[red,thick] (0, 3) -- (3, 3);
    \fill (0, 0) circle(3ex);
    \fill (3, 0) circle(3ex);
    \fill (0, 3) circle(3ex);
    \fill (3, 3) circle(3ex);
  \end{tikzpicture}$,
and
$M_u  = \begin{tikzpicture}[scale = 0.1, baseline={([yshift=-2.8ex]current bounding box.north)}]]
    \coordinate (base) at (0, 1);
    \node[left] at (0, 0) {$_1$};
    \node[left] at (0, 3) {$_2$};
    \node[right] at (3, 3) {$_3$};
    \node[right] at (3, 0) {$_4$};
    \draw[red,thick] (3, 0) -- (0, 3);
    \draw[red,thick] (0, 0) to [out = -30, in = -135] (3.5, -.5) to [out = 45, in = -60] (3, 3);
    \fill (0, 0) circle(3ex);
    \fill (3, 0) circle(3ex);
    \fill (0, 3) circle(3ex);
    \fill (3, 3) circle(3ex);
 \end{tikzpicture}$.
Then
\begin{align}
\label{eq:56}
  g_{(1, s)} = \!
  \begin{tikzpicture}[scale=0.2]
    \node[bullet] at (1, -0.5) {};
    \node[bullet] at (1,  3.5) {};
    \node[bullet] at (3,  1.5) {};
    \node[bullet] at (9, -0.5) {};
    \node[bullet] at (9,  3.5) {};
    \node[bullet] at (7,  1.5) {};
    \draw (3, 0) rectangle (7, 3); \node at (5, 1.5) {$_{P_2(z)}$};
    \draw[thick, red] (1, -0.5) to[out=0, in=-135] (3, 1.5);
    \draw[thick, red] (3, 1.5) to[out=135, in=0] (1, 3.5);
    \draw[thick, red] (7, 1.5) to[out=-45, in=180] (9, -0.5);
    \draw[thick, red] (7, 1.5) to[out=45, in=180]   (9, 3.5);
  \end{tikzpicture} \! =
  \tfrac{1}{2} \left( M_t + z M_u \right) - \tfrac{1+z}{n + zw_s} M_s \,. 
\end{align}
With four diagonal operators, we impose an arc around the crotch on either side of the cut. We find
\begin{align}
 \label{4diagex}
 g_{(1, s)}  \! = \! \tfrac{1}{2}(w_t + zw_u) - \tfrac{(w_2 w_3 + w_1 w_4) + z (w_2w_4 + w_1 w_3)}{2(n+zw_s)}.
\end{align}

\smallskip

\noindent{\bf Alternative formula for $g_{(r,s)}$.} Starting from \eqref{id-decomp}, $g_{(r,s)}$ can alternatively
be written solely in terms of $G$. The action of ${\sf uJTL}_{L_i}(n)$ on link patterns on the 2-punctured disk
allows a filtration \cite{im22} by {\em depth}: the number of arcs separating the punctures (i.e., going around the crotch of the pant).
On $2r$ points, write $G = \left[\begin{smallmatrix} G_{\cal ll}  & G_{\cal lm} \\ G_{\cal ml} & G_{\cal mm} \end{smallmatrix}\right]$
in $2 \times 2$ block form, distinguishing whether the depth is \underline{m}aximal (i.e., $r-r_1-r_2$) or \underline{l}ess.
One easily argues that $G_{\cal ll}$ is invertible.
The basis for ${\cal m}$ is ordered as $\{ u^m v_0 \}_{m=0}^{2r-1}$, where $v_0$ 
is a representative.
This is akin to the left Abelian factor of $P_{2r}(e^{i\pi s})$. To subtract the trace terms, as by the right factor of $P_{2r}(e^{i\pi s})$, we proceed 
as follows. First ensure that $G \left[\begin{smallmatrix} \ell \\ m \end{smallmatrix}\right]$ vanishes on the ${\cal l}$-components, upon right-projecting
by ${\cal P}_{12,r} = \left[\begin{smallmatrix} 0 & -G_{\cal ll}^{-1} G_{\cal lm} \\ 0 & I \end{smallmatrix}\right]$. Then ensure similarly that
$\left[\begin{smallmatrix} \ell \\ m \end{smallmatrix}\right]^T G$ vanishes on the ${\cal l}$-components, upon left-projecting by
${\cal P}_{34,r}^{\rm T} = \left[\begin{smallmatrix} 0 & 0 \\ -G_{\cal ml} G_{\cal ll}^{-1} & I \end{smallmatrix}\right]$. This gives
\begin{align}
 {\cal P}_{34,r}^{\rm T} \circ G \circ {\cal P}_{12,r} = \left[\begin{smallmatrix} 0  & 0 \\ 0 & S_r \end{smallmatrix}\right] \,,
\end{align}
where the non-zero block is the Schur complement
\begin{align}
 S_r = G_{\cal mm} - G_{\cal ml} G^{-1}_{\cal ll} G_{\cal lm} \,.
\end{align}
The end result is then
\begin{align}
 \label{gSchur}
 g_{(r,s)} = \frac{1}{(2r)^2} \sum_{j,k=0}^{2r-1} z^{j-k} (S_r)_{jk} \,.
\end{align}
For the example with four diagonal operators, we have
\begin{align}
 S_r = \left[\begin{smallmatrix} w_u & w_t \\ w_t & w_u \end{smallmatrix}\right]
 - \left[\begin{smallmatrix} w_3 & w_4 \\ w_4 & w_3 \end{smallmatrix}\right]
 \left[\begin{smallmatrix} n & w_s \\ w_s & n \end{smallmatrix}\right]^{-1}
 \left[\begin{smallmatrix} w_1 & w_2 \\ w_2 & w_1 \end{smallmatrix}\right] \,,
\end{align}
and computing \eqref{gSchur} we recover \eqref{4diagex}, up to a phase depending
on the choice of $v_0$.

\smallskip

\noindent{\bf The probabilistic method.}
CLEs describe the continuum limit of critical loop models, with individual loops locally
described by SLE. In this framework, two methods were developed to compute correlation functions
\cite{JSW,CJSW} for the bulk 2-point functions on the disk, and the results agree with the
conformal bootstrap expansions \cite{DJNRS,DJNS}. The method from \cite{JSW} uses the path
integral of SLE loops \cite{BJ}. The main ingredients are the Ward identities and the spectral
resolution for the SLE loop CFT. The method from \cite{CJSW} is based on coupling critical
systems to Liouville quantum gravity (LQG), and recovers the disk correlation functions
from the quantum disks, using an integral transform of Virasoro conformal blocks with
complementary central charges $c$ and $26-c$.

This extends naturally to the setting of sphere 4-point functions when there is a loop
separating two points from the other two. Cutting along such a loop decomposes the configuration
into a pair of 2-punctured disks. The 4-point function is then obtained by gluing
them~\cite{CJSWZ}. We here treat the case without a separating loop.

The crucial insight comes from the realization of the Virasoro minimal models
\cite{belavin1984infinite} by CLE. Dilute ADE restricted solid-on-solid (RSOS) height
configurations are in bijection with loop configurations, together with compatible heights on
the complementary domains~\cite{Pas87,He2020}. Summing over the heights yields a dilute $O(n)$
loop model. In the critical limit, the height correlations converge to minimal-model
correlations and the loops to CLE~\cite{Car07}. This realises minimal-model correlation functions as expectations of CLE observables. A limit of such observables gives $H_0$ \eqref{eq:Z}, which contains the contribution to the 4-point function from configurations without separating loops.

Consider four diagonal insertions $V_i=V_{(0,s_i)}$ in the dilute $O(n)$ model on the sphere. We parametrize the seven weights by $w_*=2\cos(2\pi\beta P_*)$ for $*\in\{1,2,3,4,s,t,u\}$. All other loops retain weight $n$. 
We denote the renormalized continuum limit of this lattice 4-point function by $Z(\boldsymbol{w}_{\rm ext};\boldsymbol{w}_{\rm ch})$, where $\boldsymbol{w}_{\rm ext}=(w_1,w_2,w_3,w_4)$ and $\boldsymbol{w}_{\rm ch}=(w_s,w_t,w_u)$.

We expand the channel weight $w_a=e^{2\pi i\beta P_a} + e^{-2\pi i\beta P_a}$ for $a\in\{s,t,u\}$ in the partition function. 
We assign each channel loop $\gamma$ a sign $\varepsilon_\gamma\in\{1,-1\}$ if it takes the phase $e^{\varepsilon_\gamma2\pi i\beta P_a}$ in the expansion. This can be interpreted as the height increment on crossing $\gamma$ from the side containing the first insertion to the other.
Let $K=\sum_\gamma \varepsilon_\gamma$ be the total height gap and $H_k$ be the contribution to $Z$ from the sector $K=k$. In the $K=0$ sector, there are equally many positive and negative signs, so the product of the channel loop phases is one. Thus $H_0$ depends only on $\boldsymbol{w}_{\rm ext}$, and
\begin{equation} \label{eq:Z}
    Z(\boldsymbol{w}_{\rm ext};\boldsymbol{w}_{\rm ch}) = H_0(\boldsymbol{w}_{\rm ext}) + \sum_{k\ne0} H_k(\boldsymbol{w}_{\rm ext};\boldsymbol{w}_{\rm ch})
\end{equation}

For the sectors $H_k$ with $k\ne0$, every contributing configuration contains a separating loop, which can be solved by methods from \cite{JSW,CJSW}. The sector $H_0$ is computed from the RSOS realization of the A-series minimal models \cite{Pas87,Car07}. 
Ribault showed that suitably normalized A-series minimal-model correlators tend to $c\leq1$
Liouville correlators at generic irrational $c$ \cite[Section~4.1 and Eq.~(6.1)]{Rib20}. In
\cite{CJSWZ}, we show that $H_0$ is exactly the 4-point correlator of the $c\le1$ Liouville theory
\cite{RS15}:
\begin{equation}\label{eq:zero-height-sector}
    H_0(\boldsymbol{w}_{\rm ext}) = C \int_{\mathbb R+i\delta}
    \frac{C^{\mathrm{L}}_{P_1,P_2,P}C^{\mathrm{L}}_{P,P_3,P_4}}{B_P^{\mathrm{L}}} \, \mathcal
    G_P(x) \, dP \ .
\end{equation}
Here $\delta > 0$, $B_P^{\mathrm{L}}$ and $C^{\mathrm{L}}_{P_1,P_2,P_3}$ are the $c\le1$ Liouville 2-
and 3-point functions \cite[Eq.~(2.21) and (2.23)]{Rib20},
$\mathcal G_P(x)=\mathcal F_P(x)\mathcal F_P(\bar x)$ is the diagonal $s$-channel block, with
$\mathcal{F}_P(x)$ chiral blocks, $C=\mathcal N_\beta\prod_{i=1}^4\ell(P_i)$ where
$\mathcal N_\beta$ depends only on $\beta$, and $\ell(P)=P\tan(2\pi\beta P)\Gamma_\beta(2P)\Gamma_\beta(-2P)$.

To derive \eqref{eq:zero-height-sector}, we assume $\beta^2 \notin \mathbb{Q}$ (the general case follows by
continuity). The Kac momenta are then dense on the real line. This was used by Ribault
\cite{Rib20} to obtain the generic 4-point function of $c\le1$ Liouville theory as a limit of
4-point functions with a degenerate insertion.  The BPZ equations then restrict the conformal
block expansion in each channel to a finite sum over the intermediate weights allowed by 
fusion.

We give a loop model realization of this limit. Choose positive integers $r,s \to \infty$ with $s$ odd and $P_{(r,s)}\to P_2$. Let $\boldsymbol{w}_{\rm ext}^{(r,s)}$ denote the external weights with $P_2$ replaced by $P_{(r,s)}$.
To construct a geometric 4-point function satisfying the BPZ equations, we choose the channel weights according to the degenerate fusion rule.
In channel $a$, let $i(a)$ be the insertion paired with insertion 2, i.e. $(i(s),i(t),i(u))=(1,3,4)$. 
In each channel, the fusion rule gives \(rs\) intermediate momenta, but leaves only $r$ distinct
channel weights since $w(P) = w(P+\beta^{-1})$, where $w(P) = 2\cos(2 \pi \beta P)$.
We therefore set, for $0\le j<r$,
\begin{equation}\label{eq: channel weight}
    P_a^{(j)}=P_{i(a)}+\frac{r-1-2j}{2}\beta \ ,\qquad
    w_a^{(j)}=w\big(P_a^{(j)}\big) \ ,
\end{equation}
and write $\boldsymbol{w}_{\rm ch}^{(j)}=(w_s^{(j)}, w_t^{(j)}, w_u^{(j)})$. Define the degenerate observable by
\begin{equation}\label{eq:degenerate-4-point-function}
    F_{r,s} = \frac{1}{r} \sum_{j=0}^{r-1}
    Z(\boldsymbol{w}_{\rm ext}^{(r,s)};\boldsymbol{w}_{\rm ch}^{(j)}).
\end{equation}

In \cite{CJSWZ}, we develop a method for proving BPZ equations for CLE correlation functions
with one degenerate insertion. In particular $F_{r,s}$ satisfies the chiral and antichiral BPZ
equations of order $rs$, and is a finite sum of conformal blocks that converges to the RHS
of~\eqref{eq:zero-height-sector}.  On the other hand, one finds that the non-zero height sectors
in $F_{r,s}$ tend to zero for $\beta^2 \notin \mathbb{Q}$, and the zero-height sector in
$F_{r,s}$ converges to $H_0(\boldsymbol{w}_{\rm ext})$. Indeed, for a signed
  configuration with $K=k$ in channel $a$, Eq.~\eqref{eq: channel weight} gives
  $ \prod_\gamma e^{2\pi i\beta P_a^{(j)}\varepsilon_\gamma} =e^{2\pi i\beta P_{i(a)}k} e^{i\pi k\beta^2(r-1-2j)}.$ Its average in
  Eq.~\eqref{eq:degenerate-4-point-function} equals one for $k=0$, and for
  $k\neq 0$ and $\beta^2\notin\mathbb{Q}$:
\[
\begin{aligned}
\frac{1}{r}\sum_{j=0}^{r-1}
\prod_\gamma e^{2\pi i\beta P_a^{(j)}\varepsilon_\gamma} =
e^{2\pi i\beta P_{i(a)}k}
\frac{\sin(\pi rk\beta^2)}
     {r\sin(\pi k\beta^2)}
\xrightarrow{r\to\infty}0.
\end{aligned}
\]
Thus, $F_{r,s}\to H_0(w_{\rm ext})$.

The sectors $H_{k \neq 0}$ can also be written as integrals along $\mathbb{R}+i\delta$ \cite{CJSWZ}. For the
2-point disk case, the discrete conformal bootstrap expansions \cite{DJNRS,DJNS} are recovered
by taking residues. For sphere 4-point functions, the expansion \eqref{globsymfac} and the
factors $g_{(r, s)}$ \eqref{id-decomp} can also be derived, but require non-trivial work
\cite{CJSWZ}.

\smallskip

\noindent{\bf Conclusions.}
We have presented two approaches for solving critical loop models. The first approach is based
on the understanding of their global symmetry, which is captured by a category based on the
periodic Temperley--Lieb algebra. The main result is \eqref{globsymfac} for sphere 4-point
functions. The non-trivial factors $g_{(r, s)}$ given by \eqref{id-decomp}, \eqref{gSchur} show
that the relation between 3- and 4-point functions is more involved than usual. They hint at the
infinite modular-tensor category structure underlying loop models. This formulation allows for a
natural generalisation to $N$-point functions on surfaces of genus $g$ \cite{rjs26}. We expect
this algebraic framework to also describe CFTs for other geometric models, such as the Potts
model, coupled models \cite{jf08}, supersymmetric spin chains \cite{Saleur_1992}, truncations of
the integer quantum Hall effect \cite{ifc11}, or web models \cite{lgj21, gjl26}. We expect the
method to extend to any geometric model based on a cellular algebra \cite{gl96}.

The second approach is probabilistic. Inspired by the known relation between RSOS models,
minimal models and Liouville theory, we realized the 4-point function of $c \leq 1$ Liouville
theory as a subsector of the correlation function of diagonal fields in CLE. This approach opens
the field for the application of CLE/LQG techniques to the study of minimal string theory
\cite{SS05}, the Virasoro minimal string and Virasoro TQFT \cite{CEMR24, CEZ2023}. We plan to
extend these results to other 4-point functions in the future.


    

\smallskip

\noindent{\bf Acknowledgements.}
JJ, PR and HS thank Max Downing, Rongvoram Nivesvivat and Sylvain Ribault for years of inspiring
collaborations and discussions on topics related to loop models.  JJ is supported by the French
Agence Nationale de la Recherche (ANR) under grant ANR-21-CE40-0003 (project CONFICA).  GC, SJ,
XS and BW\ are supported by National Key R\&D Program of China (No.\ 2023YFA1010700) and the
National Natural Science Foundation of China Grant (No. 12526204). ZZ is funded by the ERC SPRaPaF and the Swiss FNS.

\smallskip

\noindent{\bf AI Disclosure.}
The alternative formulation \eqref{gSchur} of \eqref{id-decomp} was found by frontier AI models.
We take full responsibility for the entire content of the paper.

\bibliographystyle{apsrev4-1}
\bibliography{ref}

\end{document}